\documentclass[11pt,letterpaper]{article}
\usepackage[T1]{fontenc}
\usepackage{lmodern}
\usepackage[margin=1.04in,top=0.95in,bottom=1.0in]{geometry}
\usepackage{amsmath,amssymb,amsthm,array,booktabs,microtype}
\usepackage{tikz}
\usetikzlibrary{plotmarks}
\usepackage{graphicx}
\usepackage[font=small,labelfont=bf]{caption}
\usepackage[numbers,sort&compress]{natbib}
\definecolor{link}{HTML}{145376}
\usepackage[colorlinks=true,allcolors=link,bookmarksnumbered=true]{hyperref}
\usepackage{orcidlink}
\hypersetup{pdftitle={DQI-Inspired Polynomial Filters for Molecular Trial States},
 pdfauthor={Yusheng Yang, Xuhong Song},
 pdfsubject={Quantum chemistry, phase interference and spin symmetry}}
\newcommand{\ket}[1]{\lvert #1\rangle}
\newcommand{\bra}[1]{\langle #1\rvert}
\newcommand{\braket}[2]{\langle #1\mid #2\rangle}
\newcommand{\Ftwo}{\mathbb F_2}
\newcommand{\Eh}{E_{\mathrm h}}
\newcommand{\mh}{\mathrm{m}E_{\mathrm h}}
\newcommand{\four}{\mathrm{H}_4}
\newcommand{\six}{\mathrm{H}_6}
\newcommand{\water}{\mathrm{H}_2\mathrm{O}}
\newcommand{\dfit}{\mathsf D}
\newcommand{\hfit}{\mathsf H}
\newcommand{\dz}{\mathsf D_Z}
\newcommand{\hz}{\mathsf H_Z}
\newcommand{\setL}{\mathcal L}
\newcommand{\setX}{\mathcal X}
\newtheorem{proposition}{Proposition}
\newcommand{\SummaryRows}{%
  RHF & -- & 214.5 & 0.696 & 1.000 & -- & -- \\
  Two determinants & -- & 173.5 & 0.761 & 1.000 & 39 & 37 \\
  ED on $\mathcal S$ & -- & 41.3 & 0.807 & 0.861 & 39 & 38 \\
  \addlinespace[2.5pt]
  All determinants & $\mathsf H_{Z}$ & 151.6 & 0.622 & 0.759 & 29 & 14 \\
  Matched determinants & $\mathsf H_{Z}$ & 96.3 & 0.728 & 0.809 & 37 & 31 \\
  \addlinespace[2.5pt]
  Clifford & $\mathsf D$ & 477.9 & 0.347 & 0.885 & 6 & 8 \\
  Clifford & $\mathsf D_{Z}$ & 203.3 & 0.657 & 0.890 & 21 & 20 \\
  Clifford & $\mathsf H$ & 403.5 & 0.435 & 0.883 & 13 & 14 \\
  Clifford & $\mathsf H_{Z}$ & 97.5 & 0.719 & 0.807 & 37 & 32 \\
}

\newcommand{\DegreeRows}{%
  0 & 0 & 32 & 7 & 0 & 878.8 & 878.8 & 0.178 \\
  1 & 0 & 12 & 27 & 15 & 428.7 & 419.9 & 0.408 \\
  2 & 18 & 4 & 17 & 32 & 244.4 & 205.0 & 0.588 \\
  3 & 20 & 0 & 19 & 39 & 194.0 & 126.3 & 0.689 \\
  4 & 35 & 0 & 4 & 39 & 203.3 & 97.5 & 0.719 \\
  5 & 22 & 1 & 16 & 24 & 229.5 & 94.0 & 0.720 \\
}

\newcommand{\CircuitRows}{%
  Two det. & 1.0000 & 0.8239 & 0.8239 & 3.0 & 3.0 & 3.7 \\
  \addlinespace[2.5pt]
  DQI 1 & 1.0000 & 0.6750 & 0.6750 & 36.0 & 36.0 & 53.4 \\
  DQI 2 & 0.4906 & 0.8451 & 0.4140 & 30.0 & 61.2 & 73.4 \\
  DQI 3 & 0.4828 & 0.8478 & 0.4085 & 30.0 & 62.2 & 74.5 \\
  DQI 4 & 0.4650 & 0.8545 & 0.3994 & 30.0 & 65.7 & 78.8 \\
  \addlinespace[2.5pt]
  Grouped 4 & 1.0000 & 0.8545 & 0.8545 & 13.0 & 13.0 & 15.5 \\
}

\newcommand{\FourE}{%
  \draw[rhf] plot coordinates {(0.9,56.056875) (1.0,67.841512) (1.1,81.945621) (1.2,98.740998) (1.3,118.487337) (1.4,141.280189) (1.5,167.012913) (1.6,195.357208) (1.7,225.774024) (1.8,257.563477) (1.9,289.947597) (2.0,322.164169) (2.1,353.545744)};
  \draw[twodet] plot coordinates {(0.9,35.060850) (1.0,43.887539) (1.1,54.687579) (1.2,67.795461) (1.3,83.453315) (1.4,101.758700) (1.5,122.627992) (1.6,145.778750) (1.7,170.740738) (1.8,196.902676) (1.9,223.588121) (2.0,250.139839) (2.1,275.988838)};
  \draw[matched] plot coordinates {(0.9,20.913794) (1.0,24.772713) (1.1,28.875936) (1.2,33.021108) (1.3,36.887308) (1.4,40.123696) (1.5,42.554256) (1.6,41.890979) (1.7,38.212744) (1.8,32.907392) (1.9,26.998378) (2.0,21.318202) (2.1,16.345538)};
  \draw[clifford] plot coordinates {(0.9,20.977852) (1.0,25.047351) (1.1,29.613500) (1.2,34.608132) (1.3,39.853926) (1.4,45.046196) (1.5,44.122561) (1.6,39.280400) (1.7,34.628744) (1.8,29.983656) (1.9,26.120988) (2.0,19.094849) (2.1,23.427809)};
  \draw[supportED] plot coordinates {(0.9,20.911542) (1.0,24.768566) (1.1,28.851505) (1.2,32.900689) (1.3,36.446291) (1.4,38.838285) (1.5,39.413584) (1.6,37.798947) (1.7,34.175015) (1.8,29.240373) (1.9,23.871644) (2.0,18.776767) (2.1,14.357195)};
}
\newcommand{\FourF}{%
  \draw[rhf] plot coordinates {(0.9,0.954277) (1.0,0.936464) (1.1,0.913100) (1.2,0.883055) (1.3,0.845598) (1.4,0.800767) (1.5,0.749610) (1.6,0.694165) (1.7,0.637126) (1.8,0.581282) (1.9,0.528977) (2.0,0.481775) (2.1,0.440412)};
  \draw[twodet] plot coordinates {(0.9,0.980492) (1.0,0.971346) (1.1,0.958612) (1.2,0.941229) (1.3,0.918213) (1.4,0.888930) (1.5,0.853384) (1.6,0.812402) (1.7,0.767601) (1.8,0.721098) (1.9,0.675073) (2.0,0.631370) (2.1,0.591258)};
  \draw[matched] plot coordinates {(0.9,0.986355) (1.0,0.980268) (1.1,0.971761) (1.2,0.959879) (1.3,0.943465) (1.4,0.921403) (1.5,0.893224) (1.6,0.831929) (1.7,0.785710) (1.8,0.742094) (1.9,0.705335) (2.0,0.676888) (2.1,0.656158)};
  \draw[clifford] plot coordinates {(0.9,0.986400) (1.0,0.980326) (1.1,0.971908) (1.2,0.960405) (1.3,0.945077) (1.4,0.925360) (1.5,0.851505) (1.6,0.826715) (1.7,0.803878) (1.8,0.759996) (1.9,0.718968) (2.0,0.698452) (2.1,0.679497)};
  \draw[supportED] plot coordinates {(0.9,0.986337) (1.0,0.980229) (1.1,0.971618) (1.2,0.959409) (1.3,0.942148) (1.4,0.918193) (1.5,0.886442) (1.6,0.847672) (1.7,0.805345) (1.8,0.764370) (1.9,0.728667) (2.0,0.699905) (2.1,0.677921)};
}
\newcommand{\SixE}{%
  \draw[rhf] plot coordinates {(0.9,83.798876) (1.0,100.534066) (1.1,120.716553) (1.2,144.975674) (1.3,173.765162) (1.4,207.284520) (1.5,245.415382) (1.6,287.685289) (1.7,333.281523) (1.8,381.129100) (1.9,430.021782) (2.0,478.770850) (2.1,526.330682)};
  \draw[twodet] plot coordinates {(0.9,66.732534) (1.0,81.821364) (1.1,100.193586) (1.2,122.459235) (1.3,149.066114) (1.4,180.216314) (1.5,215.801877) (1.6,255.369573) (1.7,298.135283) (1.8,343.060830) (1.9,388.982000) (2.0,434.753163) (2.1,479.368609)};
  \draw[matched] plot coordinates {(0.9,108.952189) (1.0,104.149388) (1.1,109.698813) (1.2,116.361921) (1.3,127.949251) (1.4,143.362253) (1.5,160.984980) (1.6,179.184909) (1.7,196.680564) (1.8,212.890356) (1.9,227.904256) (2.0,242.203031) (2.1,256.204817)};
  \draw[clifford] plot coordinates {(0.9,93.456327) (1.0,95.423739) (1.1,100.507125) (1.2,110.590744) (1.3,124.877037) (1.4,142.301073) (1.5,161.861854) (1.6,182.535302) (1.7,203.132179) (1.8,222.686553) (1.9,240.594443) (2.0,256.602455) (2.1,270.686315)};
  \draw[supportED] plot coordinates {(0.9,39.432446) (1.0,46.028716) (1.1,52.991229) (1.2,59.802713) (1.3,65.483104) (1.4,68.668247) (1.5,68.086797) (1.6,63.364599) (1.7,55.435351) (1.8,45.995877) (1.9,36.607215) (2.0,28.237653) (2.1,21.284072)};
}
\newcommand{\SixF}{%
  \draw[rhf] plot coordinates {(0.9,0.929344) (1.0,0.902593) (1.1,0.867824) (1.2,0.823632) (1.3,0.769494) (1.4,0.706320) (1.5,0.636644) (1.6,0.564251) (1.7,0.493333) (1.8,0.427518) (1.9,0.369214) (2.0,0.319450) (2.1,0.278131)};
  \draw[twodet] plot coordinates {(0.9,0.958866) (1.0,0.940736) (1.1,0.915954) (1.2,0.882822) (1.3,0.840110) (1.4,0.787643) (1.5,0.726737) (1.6,0.660208) (1.7,0.591831) (1.8,0.525459) (1.9,0.464192) (2.0,0.409931) (2.1,0.363378)};
  \draw[matched] plot coordinates {(0.9,0.929112) (1.0,0.925358) (1.1,0.910711) (1.2,0.874533) (1.3,0.838586) (1.4,0.790357) (1.5,0.730949) (1.6,0.663659) (1.7,0.594503) (1.8,0.530835) (1.9,0.477961) (2.0,0.436668) (2.1,0.403791)};
  \draw[clifford] plot coordinates {(0.9,0.943880) (1.0,0.932903) (1.1,0.911364) (1.2,0.885724) (1.3,0.850531) (1.4,0.804590) (1.5,0.749446) (1.6,0.687416) (1.7,0.622938) (1.8,0.561197) (1.9,0.506541) (2.0,0.461385) (2.1,0.426209)};
  \draw[supportED] plot coordinates {(0.9,0.971684) (1.0,0.959689) (1.1,0.942842) (1.2,0.918801) (1.3,0.884320) (1.4,0.835964) (1.5,0.772983) (1.6,0.701005) (1.7,0.630584) (1.8,0.570356) (1.9,0.523334) (2.0,0.488494) (2.1,0.463373)};
}
\newcommand{\WaterE}{%
  \draw[rhf] plot coordinates {(0.9,42.585940) (1.0,55.119167) (1.1,70.759019) (1.2,89.853923) (1.3,112.596573) (1.4,139.062765) (1.5,169.243892) (1.6,203.004947) (1.7,239.968772) (1.8,279.404463) (1.9,320.214172) (2.0,360.805052) (2.1,394.452700)};
  \draw[twodet] plot coordinates {(0.9,41.344557) (1.0,53.866796) (1.1,69.499411) (1.2,88.584779) (1.3,111.311780) (1.4,109.560657) (1.5,129.023107) (1.6,150.523121) (1.7,173.926981) (1.8,198.898645) (1.9,225.280901) (2.0,291.044372) (2.1,236.825494)};
  \draw[matched] plot coordinates {(0.9,35.919137) (1.0,47.564111) (1.1,62.391126) (1.2,79.829463) (1.3,99.410863) (1.4,122.637466) (1.5,122.363550) (1.6,109.384706) (1.7,95.357071) (1.8,82.006509) (1.9,71.065941) (2.0,122.053126) (2.1,112.870329)};
  \draw[clifford] plot coordinates {(0.9,32.319734) (1.0,41.369306) (1.1,52.936355) (1.2,67.265269) (1.3,84.424535) (1.4,181.276683) (1.5,153.198369) (1.6,128.309128) (1.7,106.165377) (1.8,86.722579) (1.9,69.869315) (2.0,93.578268) (2.1,86.846757)};
  \draw[supportED] plot coordinates {(0.9,26.936507) (1.0,36.086618) (1.1,47.611012) (1.2,61.732492) (1.3,78.516713) (1.4,37.551402) (1.5,39.344240) (1.6,39.163170) (1.7,36.244294) (1.8,30.861563) (1.9,24.353489) (2.0,60.493087) (2.1,60.563283)};
}
\newcommand{\WaterF}{%
  \draw[rhf] plot coordinates {(0.9,0.979357) (1.0,0.968354) (1.1,0.952131) (1.2,0.929142) (1.3,0.898008) (1.4,0.857692) (1.5,0.807660) (1.6,0.748190) (1.7,0.680828) (1.8,0.608620) (1.9,0.535332) (2.0,0.434314) (2.1,0.217848)};
  \draw[twodet] plot coordinates {(0.9,0.980023) (1.0,0.969047) (1.1,0.952802) (1.2,0.929728) (1.3,0.898443) (1.4,0.886556) (1.5,0.849338) (1.6,0.805413) (1.7,0.756159) (1.8,0.703918) (1.9,0.650768) (2.0,0.367515) (2.1,0.161043)};
  \draw[matched] plot coordinates {(0.9,0.982027) (1.0,0.971946) (1.1,0.956533) (1.2,0.934519) (1.3,0.904776) (1.4,0.857307) (1.5,0.509693) (1.6,0.447520) (1.7,0.398030) (1.8,0.363335) (1.9,0.339452) (2.0,0.336701) (2.1,0.246939)};
  \draw[clifford] plot coordinates {(0.9,0.982499) (1.0,0.973398) (1.1,0.959768) (1.2,0.940253) (1.3,0.913656) (1.4,0.384450) (1.5,0.378914) (1.6,0.370145) (1.7,0.360695) (1.8,0.352252) (1.9,0.345573) (2.0,0.362192) (2.1,0.249219)};
  \draw[supportED] plot coordinates {(0.9,0.986564) (1.0,0.978198) (1.1,0.965492) (1.2,0.947145) (1.3,0.922049) (1.4,0.945298) (1.5,0.921877) (1.6,0.888571) (1.7,0.845874) (1.8,0.800190) (1.9,0.760354) (2.0,0.375246) (2.1,0.288664)};
}

\title{\vspace{-1.5cm}\bfseries
  DQI-Inspired Polynomial Filters for\\
  Molecular Trial States}
\author{%
  Yusheng Yang\,\orcidlink{0000-0002-3584-4954}%
  \thanks{\href{mailto:yushengyangchem@gmail.com}{yushengyangchem@gmail.com}},
  Xuhong Song\thanks{\href{mailto:songxuhong93@qq.com}{songxuhong93@qq.com}}\\
  \small Arclight Quantum Computing Inc., Beijing, China%
}
\date{}

\begin{document}
\maketitle
\vspace{-1.5em}
\begin{abstract}\noindent
We construct molecular trial states by weighting basis states with a
polynomial of their diagonal energies. At fixed label probabilities,
we bound the energy gain obtainable by changing relative signs with
Pauli $Z$ gates. For a degree-four diagonal fit in a Clifford basis,
the bound certifies an energy below the lowest allowed diagonal entry
at 35 of 39 geometries of $\mathrm{H}_4$, $\mathrm{H}_6$ and
$\mathrm{H}_2\mathrm{O}$. A conditional expectation algorithm finds
such signs at all 39. When we optimize the full energy, selecting
determinants lowers the mean error, while rotating the selected basis
gives no further mean improvement. We simulate two ways to prepare
the resulting degree-four $\mathrm{H}_4$ states. Decoded quantum
interferometry (DQI) with postselection costs 65.7 CNOTs per copy on
average. Grouping coefficients classically before loading costs 13.
\end{abstract}

\section{Introduction}
Decoded quantum interferometry (DQI) encodes a classical objective in
polynomial amplitudes \cite{dqi,weighted}. In the commuting case of
Hamiltonian DQI, Clifford diagonalization gives label probabilities
proportional to squared polynomial values \cite[Sec.~5.1 and App.~B]{hdqi}.
This suggests weighting molecular basis states by a polynomial of
their diagonal energies and keeping the labels in superposition.

At fixed label probabilities, relative signs control the off-diagonal
energy. We bound the energy gain from Pauli $Z$ gates relative to the
lowest allowed diagonal entry. We then compare the gate costs of DQI
and direct loading of grouped coefficients for the same trial state.

Stabilizer approximations to molecular ground states select generators
from the Pauli terms of the Hamiltonian~\cite{li2022,wang2023}.
We combine orthogonal stabilizer states from a fixed Clifford basis
with polynomial weights and adjustable signs.

Related work uses DQI in self-consistent-field optimization
\cite{ralli2025}, searches over Clifford circuits \cite{cafqa} or
diagonalizes in selected stabilizer subspaces \cite{filip2026}.
We optimize the full molecular energy classically along three bond
stretches and simulate preparation only for $\four$.

\section{Polynomial amplitudes and Pauli signs}
Let $H$ be a real molecular Hamiltonian on $n$ occupation qubits.
A real Clifford circuit $C$ jointly diagonalizes a commuting set of
Pauli terms \cite{yen2020,berg2020}. Write
\begin{equation}
 A=C^\dagger H C=D+V,\qquad
 D_{xx}=d_x=c_0+\sum_a c_a(-1)^{v_a\cdot x},\qquad V_{xx}=0 .
 \label{eq:split}
\end{equation}
The diagonal matrix $D$ includes every term that becomes a product of
$Z$ and identity under conjugation. Here $c_0$ multiplies the identity,
$c_a$ is the signed coefficient of $Z^{v_a}$, and the dot product
is over $\Ftwo$.

Choose labels $\setL$ such that each $C\ket{x}$ with $x\in\setL$
lies in the desired sector. We henceforth restrict $A,D,V$ to these
labels. A real polynomial $P$ of degree at most $\ell$ and a mask
$s\in\Ftwo^n$ give the state
\begin{equation}
 \ket{\psi(P,s)}=C\sum_{x\in\setL}(-1)^{s\cdot x}f_x\ket{x},
 \qquad f_x=\frac{P(d_x)}{\sqrt{\sum_{y\in\setL}P(d_y)^2}} .
 \label{eq:state}
\end{equation}
We require a nonzero denominator. The mask $Z^s=\prod_i Z_i^{s_i}$
preserves the label probabilities $f_x^2$. Occupation probabilities
after $C$ can change.

Let $u$ be uniform on $\setL$. Normalizing $P(D)u$ gives $f$, so
the allowed $f$ are precisely the real unit vectors in a Krylov
space \cite{cortes2022}. With $Q_\ell$ an orthonormal basis matrix
for that space, the variational problem at fixed $s$ is
\begin{equation}
 \mathcal K_\ell(D,u)=\operatorname{span}\{u,Du,\ldots,D^\ell u\},
 \qquad
 \min_P\langle H\rangle_{P,s}
 =\lambda_{\min}(Q_\ell^\dagger Z^s A Z^s Q_\ell).
 \label{eq:krylov}
\end{equation}
The projected matrix has dimension at most $\ell+1$, but forming it
requires the off-diagonal couplings on $\setL$.

We compare two fits, each with and without a mask. The diagonal fit
$\dfit$ minimizes $\langle D\rangle$ and sets $s=0$. Its masked version $\dz$
keeps $P$ fixed and minimizes the full energy over $s$. The full
energy fit $\hfit$ solves Eq.~\eqref{eq:krylov} at $s=0$, while $\hz$
refits $P$ for each mask and takes the lowest energy. Comparing
$\dfit$ with $\dz$ isolates the effect of signs at fixed probabilities.

\section{Energy bounds for Pauli sign masks}
Fix $f$ and let $d_*=\min_{x\in\setL}d_x$. Spreading probability over
the labels costs $\delta=\sum_x f_x^2(d_x-d_*)\geq0$ in diagonal
energy. For an ordered pair $(x,y)$ the product of the mask signs
depends only on $g=x\oplus y$. Grouping pairs gives
\begin{equation}
 b_g=\sum_{\substack{x,y\in\setL\\x\oplus y=g}} f_x f_y V_{xy},
 \qquad E(s)-d_*=\delta+\sum_{g\ne0}b_g(-1)^{s\cdot g},
 \label{eq:cross}
\end{equation}
where $E(s)=\langle H\rangle_{P,s}$. Couplings in a group can cancel
before the mask is chosen.

\begin{proposition}\label{prop:phase}
For fixed normalized real $f$, put $B_\infty=\max_{g\ne0}|b_g|$ and
$B_1=\sum_{g\ne0}|b_g|$. Over all Pauli $Z$ masks,
\begin{equation}
 \delta-B_1\ \leq\ \min_{s\in\Ftwo^n} E(s)-d_*
 \ \leq\ \delta-B_\infty .
 \label{eq:phasebound}
\end{equation}
Thus $B_\infty>\delta$ guarantees a strict gain over $d_*$, while
$B_1\leq\delta$ rules one out.
\end{proposition}
\begin{proof}
The lower bound follows term by term. If all $b_g$ vanish, both
bounds are equalities. Otherwise choose $g_*$ maximizing $|b_g|$ and
average uniformly over masks satisfying
$(-1)^{s\cdot g_*}=-\operatorname{sign}(b_{g_*})$. Every other
nonzero $g$ is linearly independent of $g_*$ over $\Ftwo$, so its
sign remains balanced. The conditional mean of $E(s)-d_*$ is
$\delta-B_\infty$.

To attain at most this mean, solve the constraint for one mask bit
and substitute it into Eq.~\eqref{eq:cross}. Assign each free bit
in turn, keeping the value with the smaller conditional mean.
Only terms with all their bits assigned contribute to that mean.
The two choices average to the previous mean, so the energy bound
cannot increase. Finally recover the eliminated bit.
\end{proof}

This conditional expectation algorithm takes $O(nG)$ parity evaluations
for $G$ nonzero groups after one pass over the nonzero couplings.
It can beat $d_*$ without finding the optimal mask. The reference
$d_*$ can differ from both $E(0)$ and the Hartree--Fock energy.

\section{Molecular tests}
\subsection{Orbitals and determinant sets}
We use PySCF \cite{pyscf} with STO-3G for equally spaced linear
$\four$ and $\six$ and for symmetric stretching of $\water$ at
$104.5^\circ$. The nearest-neighbor or O--H distance $R$ runs from
$0.9$ to $2.1$~\AA\ in $0.1$~\AA\ steps. We include all orbitals
on the chains and freeze the oxygen $1s$ orbital in water. We continue
the restricted Hartree--Fock (RHF) density in $0.05$~\AA\ steps and
fix each orbital's sign by making its first largest-magnitude
coefficient positive.

Let $\setX$ contain the determinants with the target electron count,
equal spin populations and totally symmetric spatial irrep.
In the Jordan--Wigner encoding,
$w$ flips both spin occupations of the highest occupied and lowest
unoccupied RHF orbitals. We retain pairs on
$\mathcal S=\{x\in\setX:x\oplus w\in\setX\}$. With $p$ the occupied
frontier orbital's $\beta$ bit, a Hadamard on $p$ followed by three
CNOTs from $p$ to the other bits of $w$ gives
\begin{equation}
 C\ket{x\oplus t e_p}=\frac{\ket{x}+(-1)^t\ket{x\oplus w}}{\sqrt{2}},
 \qquad x\in\mathcal S,\quad x_p=0,\quad t\in\{0,1\},
 \label{eq:pair}
\end{equation}
where $e_p$ is the unit vector at $p$. Keeping both columns for every
pair preserves the span of $\mathcal S$.

To isolate the effect of selection, we fit in the determinant basis
($C=I$) on both $\setX$ and $\mathcal S$. To isolate the rotation,
we compare the matched determinants on $\mathcal S$ with the Clifford
columns in Eq.~\eqref{eq:pair}. Selection reduces 20 determinants to
8 for $\four$ and 200 to 72 for $\six$. In water, the selected set
contains 16, 24 or 20 of the 65 determinants as the frontier orbital
symmetries change.
Our two-determinant reference minimizes energy in the span of RHF and
its frontier double excitation. Exact diagonalization (ED) on
$\mathcal S$ allows independent coefficients on the whole selected set.

Full active-space diagonalization gives the nondegenerate singlet
ground state $\ket{\Psi_0}$ and energy $E_0$. We report the error
$\Delta E=\langle H\rangle-E_0$ in millihartree ($\mh$) and the
fidelity $F=|\braket{\Psi_0}{\psi}|^2$. The ground vector enters
only the diagnostics. We weight the 39 geometries equally and count
improvements exceeding $10^{-8}\,\Eh$ in energy or $10^{-8}$ in fidelity.

We rescale $D$ to $[0,1]$ and orthogonalize each Krylov vector twice.
We enumerate distinct mask actions on $\setL$ up to a global sign.
The selected supports of $\four$, $\six$ and $\water$ give 8, 128
and 64 such actions, respectively. Both label and mask counts can
grow exponentially. Degree four is the highest degree that constrains
$P$ at distinct energies in every scan, since the $\four$ Clifford
diagonal has only six distinct values.

\subsection{Energy gains at fixed probabilities}
For the degree-four Clifford diagonal fit, only two unmasked states
lie below $d_*$. Proposition~\ref{prop:phase} certifies a gain at
35 geometries (Table~\ref{tab:degree}). The masks found by conditional
expectation give $E<d_*$ at all 39, including the four unresolved
water geometries from $1.5$ to $1.8$~\AA. They match the exhaustive
$\dz$ optimum at 15 points with a mean excess of $2.31\,\mh$ over
all 39.

\begin{table}[htbp]
\centering
\caption{Clifford filters over 39 geometries. For fixed $\dfit$
amplitudes, we compare Eq.~\eqref{eq:phasebound} with exhaustive mask
search. We classify threshold ties within $10^{-8}\,\Eh$ as open.
Errors are in $\mh$.}
\label{tab:degree}
\small
\begin{tabular*}{\linewidth}{@{\extracolsep{\fill}}cccccrrr@{}}
\toprule
 & \multicolumn{4}{c}{Gain over $d_*$ with $\dz$}
 & \multicolumn{1}{c}{$\dz$} & \multicolumn{2}{c}{$\hz$}\\
\cmidrule(lr){2-5}\cmidrule(lr){6-6}\cmidrule(lr){7-8}
$\ell$ & Guaranteed & Excluded & Open & Observed & Mean $\Delta E$ & Mean $\Delta E$ & Mean $F$\\
\midrule
\DegreeRows
\bottomrule
\end{tabular*}
\end{table}

For $\six$ at $1.5$~\AA, the diagonal penalty is $41.9\,\mh$.
With $B_\infty=102.9\,\mh$ and $B_1=159.2\,\mh$, the predicted
gain lies between 61.0 and $117.4\,\mh$. Three $Z$ gates change
$\langle V\rangle$ from $+102.7$ to $-140.2\,\mh$, giving a gain
of $98.3\,\mh$ over $d_*$ without changing any label probability.

\begin{samepage}
A sharper diagonal fit can remove useful interference. At degree five
the $\four$ fit isolates the unique lowest label, so all $b_g$ vanish.
In water at $1.5$~\AA, increasing the degree
from four to five reduces $\delta$ from 38.2 to $14.1\,\mh$, but
$B_1$ falls from 90.3 to $11.3\,\mh$, ruling out a gain. Refitting
with the full energy ($\hz$) preserves the previous polynomial as a
candidate, so the optimal energy cannot increase. Fidelity still
falls at 20 geometries in this step.\par
\end{samepage}

\subsection{Effects of determinant selection, signs and basis rotation}
At degree four, restricting the unrotated $\hz$ fit to $\mathcal S$
lowers the energy at all 39 geometries and raises fidelity at 29
(Table~\ref{tab:aggregate}). The two polynomial families need not be
nested. To recover a state on $\mathcal S$, a polynomial on $\setX$
must also vanish at every excluded energy.

\begin{table}[htbp]
\centering
\caption{Degree-four fits and references. Means cover all 39 geometries.
$p_0$ is the singlet probability. The last columns count improvements
over RHF in energy and fidelity separately.}
\label{tab:aggregate}
\small
\begin{tabular*}{\linewidth}{@{\extracolsep{\fill}}lcrrrcc@{}}
\toprule
 & & \multicolumn{3}{c}{Mean} & \multicolumn{2}{c}{Better than RHF}\\
\cmidrule(lr){3-5}\cmidrule(lr){6-7}
Basis or reference & Fit & $\Delta E$ ($\mh$) & $F$ & $p_0$ & Energy & Fidelity\\
\midrule
\SummaryRows
\bottomrule
\end{tabular*}
\end{table}

\begin{figure}[htbp]
\centering
\resizebox{\linewidth}{!}{\input{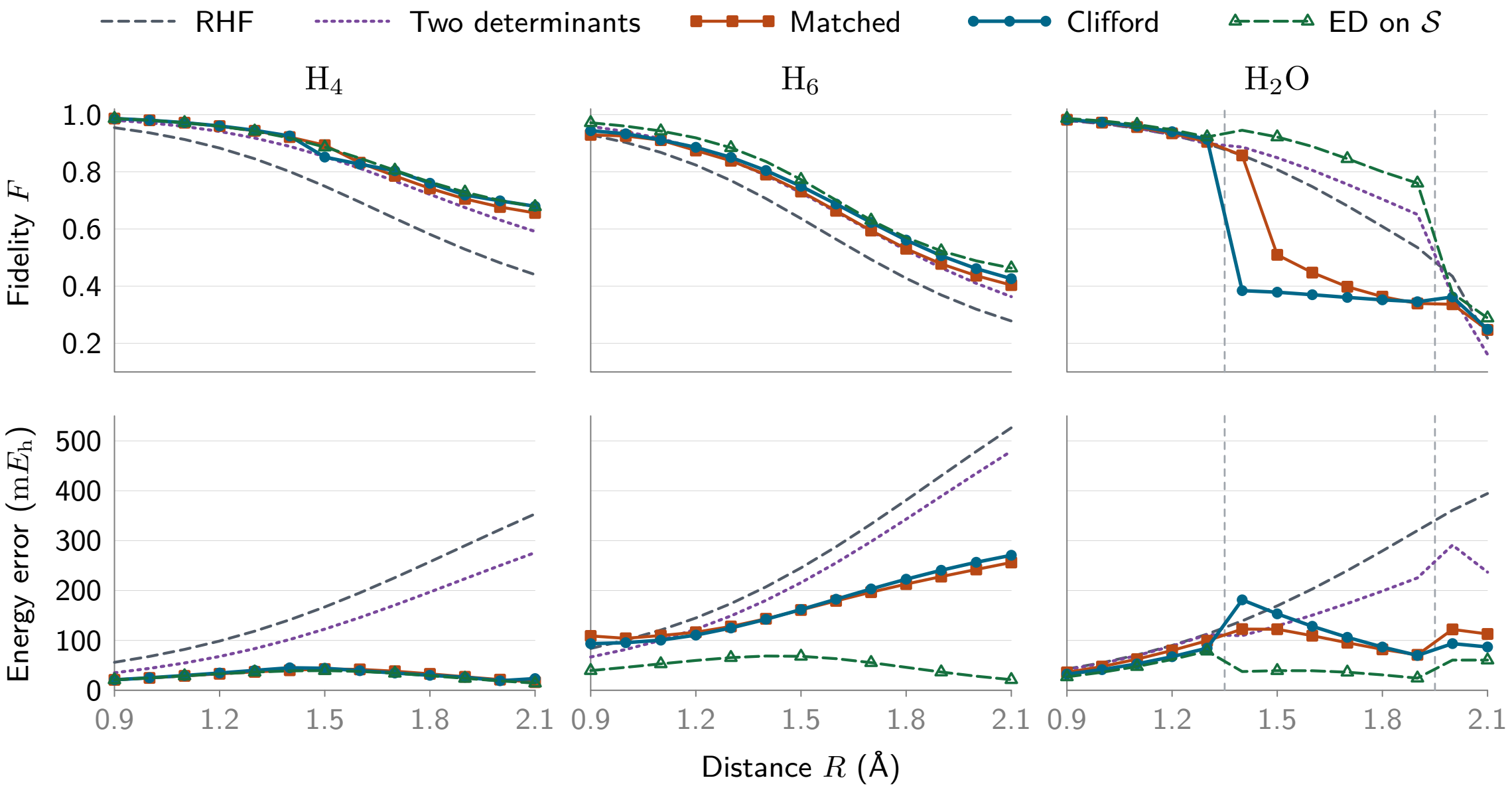}}
\caption{Fidelity and energy error along each stretch. Matched and
Clifford use degree-four $\hz$ on $\mathcal S$. Vertical lines mark
changes in the frontier orbital symmetries of water.}
\label{fig:scan}
\end{figure}

In the Clifford basis, optimizing signs alone ($\dz$) lowers the mean
error from 477.9 to $203.3\,\mh$. This reduction of $274.6\,\mh$
exceeds the $74.4\,\mh$ gained by refitting $P$ alone to the full
energy ($\hfit$). Joint optimization ($\hz$) lowers the mean error
to $97.5\,\mh$.

Rotating the matched basis raises the mean $\hz$ error from 96.3 to
$97.5\,\mh$. Fidelity improves at 32 geometries, but losses in water
lower the mean from 0.728 to 0.719 (Fig.~\ref{fig:scan}). Relative to
two determinants, Clifford $\hz$ lowers energy at 34 geometries
and raises fidelity at 28.

\paragraph{Spin of the energy minimizer.}
The selected span contains the RHF singlet at every geometry.
At 34 geometries it is not invariant under $\hat S^2$. In all 34
cases, unconstrained ED on $\mathcal S$ mixes spin sectors and
lowers the energy below that of any singlet in the selected span.
The mean singlet weight over all 39 geometries is 0.861.

For a singlet ground state, $F\leq p_0=\|\Pi_{S=0}\psi\|^2$. In water
at $1.5$~\AA, Clifford $\hz$ lowers the RHF energy by $16.0\,\mh$
yet reduces fidelity from 0.808 to 0.379. The energy minimizer has
$p_0=0.465$, although the same family can reach $p_0=0.999986$.

\pagebreak[3]
\paragraph{Singlet representability.}
The allowed columns of $C$ give an isometry $W_s=C_{\setL}Z^s Q_\ell$.
The least nonsinglet weight over all polynomials and masks is
\[
 \min_{s,\,\|v\|=1}\|(I-\Pi_{S=0})W_s v\|^2
 =\min_s\sigma_{\min}^2\big((I-\Pi_{S=0})W_s\big).
\]
We use the full-sector projector and a $10^{-10}$ singular-value cutoff.
At degree four, the matched and Clifford families admit singlets at all
13 $\four$ geometries and at 13 and 7 water geometries, respectively.
On $\six$, the smallest singular values are 0.00812 and 0.0177, ruling
out exact singlets. Across the 13 geometries the minimum nonsinglet
weight ranges from $6.60\times10^{-5}$ to $4.10\times10^{-4}$ for matched
determinants and from $3.12\times10^{-4}$ to $2.08\times10^{-3}$ for Clifford states.

\section{Two preparations of the same trial state}\label{sec:circuit}
For $\four$, the affine map $L(u)=60\oplus(105u_1)\oplus(153u_2)
\oplus(2u_3)$ indexes the eight labels by $u\in\Ftwo^3$. The low
four bits encode $\beta$ and the high four encode $\alpha$. Each
block lists occupied then virtual RHF orbitals from low to high bits,
increasing in energy within each group. With $\chi_j=(-1)^{u_j}$,
\begin{equation}
 d_{L(u)}=c_0+c_1\chi_1+c_2\chi_2+c_3\chi_1\chi_2+c_4\chi_3 .
 \label{eq:h4diag}
\end{equation}
We expand the fitted Clifford $\hz$ polynomial in four independent signs,
\begin{equation}
 P\left(c_0+\sum_{j=1}^4 c_j z_j\right)
 =\sum_{y\in\Ftwo^4}a_y\prod_{j=1}^4 z_j^{y_j},\qquad z_j^2=1 .
 \label{eq:pilot}
\end{equation}
Substituting $(\chi_1,\chi_2,\chi_1\chi_2,\chi_3)$ for the signs
maps two indices $y$ to each parity $k$. Define
\begin{equation}
 k(y)=\mathsf M y=(y_1\oplus y_3,y_2\oplus y_3,y_4),\qquad
 \tilde a_k=\sum_{y:\,\mathsf M y=k}a_y .
 \label{eq:grouped}
\end{equation}
The grouped coefficients satisfy $\sum_k\tilde a_k(-1)^{u\cdot k}=P(d_{L(u)})$.

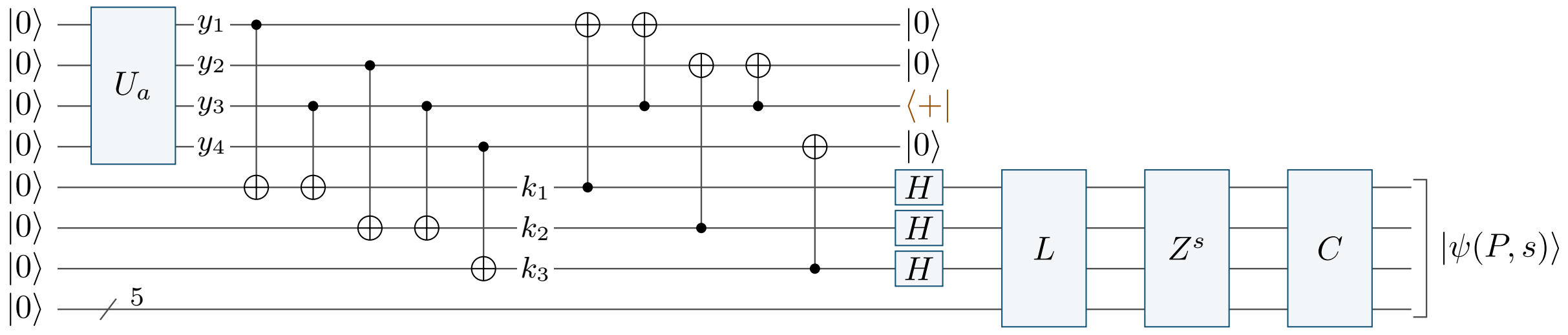
\begin{figure}[htbp]
\centering
\resizebox{\linewidth}{!}{
\begin{tikzpicture}[x=1cm,y=-.43cm,font=\small,
  gate/.style={draw=link,fill=link!5,minimum width=.89cm,inner sep=1pt},
  wire/.style={draw=black!70,line width=.45pt}]
  \foreach \j in {0,...,7}{
    \node[left] at (0,\j) {$\ket{0}$};
    \ifnum\j<4
      \draw[wire] (0,\j)--(8.9,\j);
    \else
      \draw[wire] (0,\j)--(14.3,\j);
    \fi
  }
  \draw[wire] (.45,7.26)--(.62,6.74);
  \node[above,font=\scriptsize,inner sep=1pt] at (.84,7) {5};
  \node[gate,minimum height=1.66cm] at (.8,1.5) {$U_a$};
  \foreach \i in {1,...,4}
    \node[fill=white,inner sep=1pt,font=\footnotesize] at (1.63,\i-1) {$y_{\i}$};
  \foreach \x/\c/\t in {2.1/0/4,2.7/2/4,3.3/1/5,3.9/2/5,4.5/3/6,
                         5.6/4/0,6.2/2/0,6.8/5/1,7.4/2/1,8/6/3}{
    \draw[wire] (\x,\c)--(\x,\t);
    \fill (\x,\c) circle[radius=1.55pt];
    \draw[fill=white] (\x,\t) circle[radius=3.6pt];
    \draw (\x-.126,\t)--(\x+.126,\t) (\x,\t-.29)--(\x,\t+.29);
  }
  \foreach \j in {0,1,3} \node[right,inner sep=1pt] at (8.9,\j) {$\ket{0}$};
  \node[right,inner sep=1pt,text=orange!60!black] at (8.9,2) {$\bra{+}$};
  \foreach \j in {1,2,3}{
    \node[fill=white,inner sep=1pt,font=\footnotesize] at (5.05,\j+3) {$k_{\j}$};
    \node[gate,minimum height=.37cm,minimum width=.5cm] at (9.1,\j+3) {$H$};
  }
  \foreach \x/\g in {10.42/L,11.93/Z^s,13.44/C}
    \node[gate,minimum height=1.66cm] at (\x,5.5) {$\g$};
  \draw[wire] (14.32,3.81)--(14.46,3.81)--(14.46,7.19)--(14.32,7.19);
  \node[right] at (14.46,5.5) {$\ket{\psi(P,s)}$};
\end{tikzpicture}}
\caption{Postselected $\four$ circuit for degrees two through four.
The bottom wire groups five data qubits. At degree one a Toffoli
replaces the $\bra{+}$ projection.}
\label{fig:dqi}
\end{figure}

\paragraph{Reversible decoding and postselection.}
In DQI, $U_a$ loads $a/\|a\|_2$ on four work qubits and CNOTs
accumulate the syndrome $k=\mathsf M y$ on three data qubits
\cite{dqi,weighted}. In $(y_1,y_2,y_3,y_4)$ order,
$\ker\mathsf M=\{0000,1110\}$ has minimum distance $d_{\min}=3$.
In Eq.~\eqref{eq:pilot}, $a_y\ne0$ implies that $y$ has weight at most $\ell$.
Two such strings differ in at most $2\ell$ bits, so $k$ determines
$y$ uniquely when $2\ell<d_{\min}$.

We clear $y_1,y_2,y_4$ using $k$ and $y_3$. At $\ell=1$, a Toffoli
erases $y_3=k_1k_2$ reversibly, giving $p_{\rm acc}=1$. At degrees
two through four, $0010$ and $1100$ both have nonzero coefficients
at every geometry and share $k=110$. Thus $k$ alone cannot identify
the input for reversible erasure. Projecting $y_3$ onto $\ket{+}$
coherently sums each pair with a factor $1/\sqrt{2}$ (Fig.~\ref{fig:dqi}), so
$p_{\rm acc}=\|\tilde a\|_2^2/(2\|a\|_2^2)$.

\paragraph{Direct grouping.}
We sum the pairs classically and load $\tilde a/\|\tilde a\|_2$ on
three data qubits. Both circuits finish with three Hadamards, $L$,
$Z^s$ and $C$. Grouping prepares the same state deterministically
on eight qubits, while DQI uses twelve.

\begin{table}[htbp]
\centering
\caption{Ideal $\four$ preparations by degree. We divide preparation
CNOTs by $p_{\rm acc}$ or $p_{\rm acc}F$ before averaging over 13
geometries. $F$ is conditional on acceptance.}
\label{tab:circuit}
\small
\begin{tabular*}{\linewidth}{@{\extracolsep{\fill}}lrrrrrr@{}}
\toprule
 & \multicolumn{3}{c}{Probabilities} & \multicolumn{3}{c}{Mean CNOT count}\\
\cmidrule(lr){2-4}\cmidrule(lr){5-7}
Circuit & $p_{\rm acc}$ & $F$ & $p_{\rm acc}F$ & Per attempt & Per copy & Per $E_0$ outcome\\
\midrule
\CircuitRows
\bottomrule
\end{tabular*}
\end{table}

\paragraph{Gate counts.}
Both preparations match all 52 targets within $10^{-10}$ in squared
overlap. We use the generic dense loader \texttt{prepare\_state} in
Qiskit 2.6.2 with all-to-all connectivity at optimization level zero. Degrees one
through four have 5, 11, 15 and 16 nonzero $a_y$, yet loading always
costs 11 CNOTs for DQI and 4 for grouping. Accumulating $k$ and
clearing three bits cost 5 CNOTs each. The maps $L$ and $C$ cost
6 and 3, respectively. The degree-one Toffoli adds 6. DQI 1 uses
25 CNOTs excluding $U_a$, versus 13 in total for Grouped 4
(Table~\ref{tab:circuit}). For two determinants, one $R_y$ sets the
amplitudes on qubit $p$, which controls three CNOTs.

Independent retries raise the degree-four DQI cost from 30 CNOTs
per attempt to 65.7 per copy. An ideal energy measurement gives
$E_0$ with probability $p_{\rm acc}F$ per attempt \cite{bauer2020}.
At every geometry DQI 4 improves $F$ over DQI 1 but lowers
$p_{\rm acc}F$. Two determinants cost the fewest preparation CNOTs
per ground-energy outcome. We do not simulate phase estimation.

\section{Gate complexity of DQI and direct grouping}\label{sec:prep-cost}
Suppose $\setL$ is affine with $2^q$ labels and the diagonal has
$t$ nonconstant parity terms in its $q$ binary coordinates.
Let $\rho$ be the binary rank of
the corresponding $q\times t$ matrix $\mathsf M$. Since $z_j^2=1$,
each monomial contains at most $\ell$ distinct signs after reduction.
The number $K$ of nonzero grouped amplitudes is bounded by both the
number of parity images and the number of possible subsets,
\begin{equation}
 K\leq\min\{2^\rho,S_\ell(t)\},\qquad
 S_\ell(t)=\sum_{j=0}^{\min(\ell,t)}\binom{t}{j}.
 \label{eq:grouped-size}
\end{equation}
At fixed $\ell$, expanding the polynomial takes $O((t+1)^\ell)$
arithmetic operations. Given the grouped list, sparse loading on
$q\geq 2$ qubits takes $O(qK/\log q+q)$ single-qubit gates and
CNOTs with two ancillas \cite{mao2024}. Thus direct grouping already
has a polynomial gate bound for polynomially many parity terms and
fixed degree, assuming the fitted coefficients are available.

With independent retries, DQI saves gates per copy precisely when
$G_{\rm DQI}/p_{\rm acc}<G_{\rm grp}$, where each $G$ counts gates
per attempt. At fixed degree, DQI could still reduce the polynomial
exponent. A superpolynomial gate advantage over explicit grouping
would require $\ell$ to grow enough for $K$ to become superpolynomial.
Even then, structured grouped amplitudes may admit a short circuit.

One promising regime for DQI combines efficient loading by $U_a$
with efficient reversible decoding. If the minimum distance of
$\ker\mathsf M$ exceeds $2\ell$, decoding is unique, but finding the
preimage may still be costly \cite{dqi}.

Postselection can be expensive outside this regime. Consider
extending Fig.~\ref{fig:dqi} by retaining
$t-\rho$ work bits that together with $k$ specify $y$. Projecting
each onto $\ket{+}$ gives
\begin{equation}
 p_{\rm acc}=\frac{\sum_k|\tilde a_k|^2}{2^{t-\rho}\sum_y|a_y|^2}
 \leq\frac{S_\ell(t)}{2^{t-\rho}} .
 \label{eq:projection-cost}
\end{equation}
Cauchy--Schwarz gives the inequality since each group has at most
$S_\ell(t)$ nonzero terms. At fixed degree, if $t-\rho$ grows linearly
in $t$, this projection requires exponentially many attempts on
average. The bound applies only to this projection. Reversible erasure
at degree one on $\four$ illustrates how to avoid it.

The 72 selected $\six$ labels cannot form an affine space, and the
water support changes with geometry. A comparison at larger sizes
must account for encoding the physical labels and for the degree
needed at fixed accuracy. A gate advantage for DQI remains open.

\section{Conclusion}
A single group of off-diagonal couplings can certify an energy gain
from Pauli signs alone. In these three minimal-basis scans, determinant
selection and sign optimization account for the main improvements.
The frontier rotation gives no additional mean gain. On $\four$,
classical grouping preserves the fitted state and removes the cost
of postselection.

\paragraph{Code and data.}
The scripts, per-geometry results and reproduction instructions are
available in the repository at
\url{https://github.com/yushengyangchem/dqi-mts}. The arXiv source
contains the manuscript source files.

\paragraph{Acknowledgements.}
The authors acknowledge the use of artificial intelligence tools for
manuscript editing and assistance with research code.

\clearpage
\begingroup
\renewcommand{\bibfont}{\raggedright}
\interlinepenalty=10000
\setlength{\bibsep}{4pt plus 0.5pt minus 0.5pt}
\urlstyle{same}
\newcommand{\doi}[1]{\mbox{\href{https://doi.org/#1}{doi:\nolinkurl{#1}}}}
\bibliographystyle{unsrtnat}
\bibliography{references}
\endgroup
\end{document}